\documentclass[11pt,a4paper]{article}
\usepackage{jheppub}
\usepackage{physics}
\title{Off-shell expansion relations for the nonlinear sigma model}
\author{Wan-Tao Peng}
\affiliation{Department of Physics, Zhejiang Sci-Tech University, 310018 Hangzhou, China}
\emailAdd{2024210104026@mail.zstu.edu.cn}
\abstract{We apply transmutation operators to Yang--Mills BCJ numerators and derive two graphic rules for the nonlinear sigma model  from the pairing and product forms of the longitudinal operator. The pairing form reproduces the standard on-shell rule up to an overall sign, and the product-form rule extends directly off shell. Combining the product-form numerators with off-shell unifying relations for multiparticle currents, we obtain the NLSM expansion relations with one external leg off-shell.}

\begin{document}

\maketitle

\section{Introduction}
Relations among scattering amplitudes reveal structures shared by different theories. People have already obtained a series of amplitude relations at tree level. The Kawai--Lewellen--Tye (KLT) relations express gravity tree amplitudes as bilinear combinations of color-ordered YM amplitudes \cite{KLTOriginal,KLTKernel}. The unifying relations, for example, use differential operators to map Yang--Mills (YM) tree amplitudes to amplitudes in Yang--Mills--scalar (YMS) theory, bi-adjoint scalar (BS) theory, and the nonlinear sigma model (NLSM) \cite{CheungShenWen}. Expansion relations express amplitudes of one theory as linear combinations of amplitudes of another \cite{FengLiZhouEYM,DongHeHou}. In particular, YM and NLSM tree amplitudes can be expanded in BS amplitudes, with Bern--Carrasco--Johansson (BCJ) numerators as the expansion coefficients \cite{DuTeng,ZhouUnifiedExpansions,DuFu}. 

At one-loop level, there are still many relations that have been found. Relations among 1-loop integrands include KLT relations, unifying relations between different theories, and BCJ relations within YM theory \cite{HeSchlottererOneLoopKLT,ZhouOneLoopUnifying,DuLuoOneLoopBCJ}. The success of relations established at tree level and at one loop motivate the study of their higher-loop counterparts. However, higher loop structures are so complicated that it is difficult to uncover relations between higher loop integrands. One way to reach higher loops is to sew pairs of off-shell legs of lower loop diagrams, which needs the off-shell tree-level objects in the end. An advantage of the off-shell method is that sewing off-shell legs to construct a loop is very simple. This sewing procedure has been applied in the 1-loop integrands \cite{GomezEtAl} and finally in the multi-loop case \cite{Tao:2025fch,Tao:2025pnt,Tao:2026irg}\footnote{A celestial amplitude application is available in \cite{Tao:2023wls,Chattopadhyay:2024kdq}}. Based on the success of the sewing procedure, transporting the off-shell tree-level amplitude relations \cite{WuDu,Tao:2022nqc,ChenTao,Tao:2023yxy,Tao:2024vcz} to the loop integrands is promising. At one-loop level, this approach has been used to extend the tree-level unifying relations \cite{ChenTao,GuoYan,Yan:2026bvj}. In contrast, expansion relations among one-loop integrands from the off-shell sewing procedure remain unexplored. This motivates us to extend tree-level amplitude expansions to off-shell as a step toward constructing their one-loop counterparts by sewing. 

%(KLT,unifying relation)   (one loop , tree to higher loops) (complexity of higher loops) (simple solution:  sewing off-shell legs to loops) (recent development) (lack of expansion relations) (conclusion to loop)

In this paper, we focus on the off-shell expansion relations of the NLSM. We use its cubic $XYZ$ representation, in which $X^\mu$ and $Z^\mu$ are vector fields and $Y$ is a scalar field \cite{CheungShen}. We mainly focus on the off-shell Y-currents from the perturbiner method \cite{MizeraSkrzypek,LipinskiJusinskas:2026ctz}. Based on the validness of the off-shell unifying relation, we want to obtain the off-shell expansion relation of Y-currents from the one of gluon currents \cite{WuDu}. This process also relies on the off-shell generalization of the graphic rules, which is used to calculate the BCJ numerators \cite{Du:2017kpo,Hou:2018bwm,Du:2019vzf,Tian:2021dzf}. However, the graphic rules for NLSM proposed in \cite{Du:2017kpo} is not easy to generalize. In this paper we derive two different graphic rules for NLSM using the unifying relations, one matches \cite{Du:2017kpo} and the other, which is equivalent, is easy to generalize to off-shell. And finally, the off-shell expansion relations for Y-currents can be constructed using this new graphic rules.

Section~2 reviews the transmutation operators, the YM graphic rule, and the BG recursions and YM current decomposition. Section~3 derives the two NLSM graphic rules. Section~4 establishes the exact expansion of the NLSM current with one off-shell leg. Section~5 summarizes the results and discusses possible extensions.

%The construction of tree amplitudes of one leg off-shell in theory can be followed by the method of Berends-Giele(BG) currents. Such construction can be generalized to off-shell amplitude of tree Feynman graphs, which is used in constructing high loops integrand in Feynman graph. In fact we have more construction of tree amplitudes such as the Bern-Carrasco-Johansson(BCJ) relations and  Cachazo-He-Yuan(CHY) method. The two construction can induce the graphic rules for tree level amplitudes. In these relations the graphic rules is used in inducing the BCJ numerators of amplitude in expansion. The on-shell expansion can be obtained by BG currents quite directly, but the off-shell is more hard in theory. The unifying relations can help finding the off-shell expansion relation of amplitudes. Although it is induced from on-shell amplitudes, it has been generalized to off-shell amplitudes by BG method. The transmutation operator of unifying relations is universally useful in tree level amplitudes.
%
%In this work we give the two graphic rules of NLSM induced from unifying relation and graphic rules of YM. The transmutation operator has two forms and the corresponding numerators is different but the on-shell amplitudes is same. 

\section{Preliminary}
We review the unifying relations and the YM graphic rule. The unifying relations connect amplitudes in different theories by transmutation operators that act on contractions of momenta and polarization vectors. In particular, these operators map YM amplitudes to NLSM amplitudes. Color-kinematics duality expresses YM amplitudes in terms of color factors, propagators and BCJ numerators. The gauge group fixes the color factors, and graphic rules determine the numerators. We take the external legs on shell in the unifying relations and graphic rules below.
\subsection{The unifying relations of YM and NLSM}
For massless external particles, the on-shell and transversality conditions are $p_i p_i=0$ and $\epsilon_i p_i=0$, and momentum conservation requires $\sum_i p_i=0$. A transmutation maps an amplitude $A$ to $\mathcal{T}\cdot A$. Terms that vanish under the on-shell conditions and momentum conservation may be added without changing the physical amplitude. Treating the amplitude as a function of the contractions $p_i p_j$, $p_i e_j$ and $e_i e_j$ for $i\ne j$, we define the momentum-conservation combination $\mathcal{P}_v$ and the Ward operator $\mathcal{W}_i$ by
\begin{align}
	\mathcal{P}_v &\equiv \sum_i p_i\cdot v ,\\
	\mathcal{W}_i &\equiv  \sum_v p_i v \partial_{e_i v},
\end{align} where $v$ is a fixed momentum or polarization vector in $\mathcal{P}_v$ and runs over all such vectors in $\mathcal{W}_i$. Since $\mathcal{P}_v=(\sum_i p_i)\cdot v$, it vanishes by momentum conservation. Gauge invariance gives $\mathcal{W}_i\cdot A=0$. These conditions constrain the transmutation operators \cite{CheungShenWen},
\begin{align}
	&\mathcal{T}_{ij}  \equiv \partial_{e_i e_j},\\
	&\mathcal{T}_{ijk} \equiv \partial_{p_i e_j} - \partial_{p_k e_j},\\
	&\mathcal{T}_{ijkl}  \equiv \partial_{p_i p_j} -\partial_{p_k p_j} + \partial_{p_k p_l} - \partial_{p_i p_l}, 
\end{align} where $\mathcal{T}_{ij}$ is gauge invariant and converts the two selected gluons into scalars. In the insertion operator $\mathcal{T}_{ijk}$, the middle index $j$ labels the polarization on which the derivative acts. Once $i$ and $k$ have been transmuted, $\mathcal{T}_{ijk}$ inserts the scalar $j$ between them in the scalar trace. For a given ordering $\alpha$, the trace operator is given by the product
\begin{equation}
 	\mathcal{T}[\alpha] \equiv \mathcal{T}_{\alpha_1 \alpha_n} \prod_{i=2}^{n-1} \mathcal{T}_{\alpha_{i-1}\alpha_{i} \alpha_n}.
\end{equation}
The longitudinal operators are defined by
\begin{align}
	L_i &\equiv \sum_{j} p_i p_j \partial_{e_i p_j},\label{eq:Li}\\ 
	L_{ij} & \equiv -p_i p_j \partial_{e_i e_j},
\end{align} where the sum runs over all momenta except $i$ itself in the amplitude. These operators transmute gluons into derivatively coupled longitudinal modes. The trace operator gives $L_{ij}=-p_ip_j\mathcal{T}_{ij}$. For distinct $i$ and $j$, the gauge variation of $L_i$ follows from
\begin{equation}
 [L_i,\mathcal{W}_j]=-L_{ij},
\end{equation}
so $L_i$ is effectively gauge invariant when the right-hand side annihilates amplitudes. This commutator relates products of longitudinal operators to sums over pairings,
\begin{align}
	L_i L_j &= L_{ij} + \dots,\\
	L_i L_j L_k L_l &= L_{ij} L_{kl}+L_{ik} L_{lj}+L_{il} L_{jk}+\dots ,
\end{align} where the ellipses include terms with a Ward operator on the right and terms involving $\Delta_i$. More generally,
\begin{equation}
	L = \prod_{i} L_i = \sum_{\rho} \prod_{i,j\in \text{pair}} L_{ij} + \dots,
\end{equation} where the first product runs over the gluon legs in the amplitude. In the second expression, $\rho$ ranges over partitions of these legs into pairs and the product runs over the pairs $(i,j)$ in each partition.
The ellipsis records the additional terms that arise when the product of $L_i$ operators is expressed in pairing form.

Applying these operators to a YM amplitude gives the unifying relations
\begin{align}
	\mathcal{A}_{\text{YMS}} &= \mathcal{T}[i_1 j_1] \dots \mathcal{T}[i_m j_m]\cdot \mathcal{A}_{\text{YM}},\\
	\mathcal{A}_{\text{BI}} &= \mathcal{T}[i_1\dots i_n]\cdot \mathcal{A}_{\text{YM}},\\
	\mathcal{A}_{\text{NLSM}} &= L \cdot\mathcal{T}[i_1 i_n] \cdot \mathcal{A}_{\text{YM}},\label{eq:nlsm transmutation}
\end{align} where $YMS$ denotes YM-scalar theory, $BI$ denotes Born--Infeld theory, and $BS$ denotes the bi-adjoint scalar theory. In the Cachazo--He--Yuan (CHY) formulation, operations such as dimensional reduction connect the tree-level integrands of different theories \cite{CHYNLSM}. Transmutation operators act directly on the corresponding CHY integrands \cite{ZhouFengCHY,BollmannFerro}. Since Lorentz-invariant amplitudes depend on contractions of momenta and polarization vectors, transmutation can carry the BCJ relations from YM theory to other theories.

\subsection{Graphic rules for YM}
The tree-level YM amplitude has the cubic-graph representation
\begin{equation}
	 \mathcal{M}^{\text{YM}}(1,\dots,n) = \sum_{i\in cubic} \frac{c_{i } n_{i}}{D_{i}},
\end{equation} where $c_i$ is the color factor, $n_i$ is the kinematic numerator and $D_i$ is the product of propagator denominators for graph $i$. The sum runs over all cubic trees with $n$ external legs. Quartic vertices can be included by representing each as a pair of cubic vertices with an explicit propagator and a compensating factor in the numerator. Color-kinematics duality states that when the color factors obey
\begin{equation}
	c_i + c_j +c_k =0,
\end{equation} the corresponding kinematic numerators obey
\begin{equation}
	n_i + n_j + n_k = 0. \label{eq:bcj relation}
\end{equation} The numerator representation has the freedom to redistribute contact terms between diagrams \cite{BCJ}. At four points, in the sign convention of \eqref{eq:bcj relation}, the shift $\Delta_x=\omega x$ for $x=s,t,u$ preserves the amplitude by the color Jacobi identity and preserves the numerator Jacobi identity because $s+t+u=0$. At arbitrary multiplicity, a shift $n_i\to n_i+\Delta_i$ preserves the amplitude when
\begin{equation*}
 \sum_{i\in\mathrm{cubic}}\frac{c_i\Delta_i}{D_i}=0.
\end{equation*}
This is the generalized gauge transformation\cite{BCJdoublecopy}. If the shifted numerators are also required to obey \eqref{eq:bcj relation}, then $\Delta_i+\Delta_j+\Delta_k=0$ for every Jacobi triplet in that sign convention. The graphic rule below supplies a choice of numerators.
\paragraph{The DDM representation}
We use the Del Duca--Dixon--Maltoni (DDM) basis of half-ladder color factors \cite{DDM}. The corresponding color-ordered tree-level YM amplitude decomposes into BS double-partial amplitudes \cite{CHYScalars},
\begin{equation}
	\mathcal{A}^{\text{YM}}(1,\dots,n) = \sum_{\beta \in P(2,\dots,n-1)} n^{\text{YM}}(1,\beta,n)\, \mathcal{A}^{\text{BS}}_{n}(1,\dots,n\,|\,1,\beta,n),
	\label{eq:DDM}
\end{equation} where the external legs $1$ and $n$ are fixed and $\beta$ runs over the $(n-2)!$ permutations of $2,\dots,n-1$. The BS amplitude $\mathcal{A}^{\rm BS}_{n}(1,\dots,n|1,\beta,n)$ has color orderings $(1,2,\dots,n)$ and $(1,\beta,n)$. The coefficients $n^{YM}(1,\beta,n)$ of the DDM expansion are the BCJ numerators in the DDM basis. They are polynomials in $p_ip_j$, $\epsilon_ip_j$ and $\epsilon_i\epsilon_j$ and can be evaluated at tree level using the spanning-tree rule of Du and Teng \cite{DuTeng}.

\paragraph{Step 1. Constructing the trees for $\beta$}
Given an ordering $\beta\in S(2,\dots,n-1)$, we define the total order
\begin{equation}
	1\prec \beta(1)\prec \beta(2)\prec \cdots \prec \beta(n-2)\prec n .
	\label{eq:increasing order}
\end{equation}
A spanning tree on the labels $1,\dots,n$ is an \emph{increasing tree} with respect to \eqref{eq:increasing order} if it is rooted at particle $1$ and its labels increase along every path from the root. There are $(n-1)!$ such trees. Particle $n$ comes last in the total order and is always a leaf.

\paragraph{Step 2. Identifying the master chain and planted nodes}
In each tree, the unique path from the root $1$ to the leaf $n$ is the \emph{master chain}. If the chain contains $s$ nodes other than $1$ and $n$, we write it as
\begin{equation}
	G=\{1,\alpha(1),\alpha(2),\dots,\alpha(s),n\}
\end{equation}
where $G$ contains the nodes of the master chain. The remaining $m=n-2-s$ nodes,
\begin{equation}
	H=\{h_1,h_2,\dots,h_m\},
\end{equation}
are the planted nodes. Their subtrees attach to the master chain at the nodes $\{1,\alpha(1),\dots,\alpha(s)\}$.

\paragraph{Step 3. Evaluating the graphs}
The contribution of each tree constructed in step~1 is obtained as follows.
\begin{itemize}
	\item[(i)] The master chain contributes the factor
	\begin{equation}
		W(1,\alpha,n)=\epsilon_1\cdot F_{\alpha(1)}\cdot F_{\alpha(2)}\cdots F_{\alpha(s)}\cdot\epsilon_n ,
		\label{eq:W}
	\end{equation}
	where the endpoints supply the polarization vectors and each internal node supplies its linearised field strength,
	\begin{equation}
		(F_i)^{\mu\nu}\equiv p_i^\mu\epsilon_i^\nu-\epsilon_i^\mu p_i^\nu .
		\label{eq:F}
	\end{equation}
	\item[(ii)] Use the reference order $\rho_{\mathrm{ref}}=(2,3,\dots,n-1)$ for every permutation $\beta$. For a given tree, let $\rho$ be the ordered list obtained by retaining only the labels in $H$. If $H$ is nonempty, start at its first label $\rho(1)$ and follow the tree towards the master chain. A path ends at a node of the master chain or at a previously traversed planted node. Denoting this endpoint by $V_1$, we write the path as
	\begin{equation}
		P^{[1]}=\{\phi(1),\phi(2),\dots,\phi(\ell),V_1\} , \qquad \phi(1)=\rho(1) .
		\label{eq:P1}
	\end{equation}
	Remove $\phi(1),\dots,\phi(\ell)$ from $\rho$ and construct the next path in the same way, starting at the first remaining label in $\tilde\rho\equiv\rho\setminus\{\phi(1),\dots,\phi(\ell)\}$,
	\begin{equation}
		P^{[2]}=\{\tilde\phi(1),\tilde\phi(2),\dots,\tilde\phi(t),V_2\} , \qquad \tilde\phi(1)=\tilde\rho(1) .
		\label{eq:P2}
	\end{equation}
	Repeat this procedure until every planted node in $\rho$ has been traversed.
	\item[(iii)] The first node of a path contributes its polarization vector, and the internal nodes contribute their field strengths in traversal order. The endpoint contributes its momentum, whether it lies on the master chain or among the planted nodes. For example, the first two paths contribute
	\begin{align}
		P^{[1]}:\quad &\epsilon_{\phi(1)}\cdot F_{\phi(2)}\cdots F_{\phi(\ell)}\cdot p_{V_1} ,\\
		P^{[2]}:\quad &\epsilon_{\tilde\phi(1)}\cdot F_{\tilde\phi(2)}\cdots F_{\tilde\phi(t)}\cdot p_{V_2} .
	\end{align}
	\item[(iv)] Multiply the master-chain factor and the path factors by the phase $(-1)^m$ to obtain the weight of one tree. The numerator $n^{YM}(1,\beta,n)$ is the sum of these weights over the $(n-1)!$ increasing trees.
\end{itemize}
The rule originates in the CHY integrand for YM theory. Expanding the reduced Pfaffian $\mathrm{Pf}'(\Psi)$ in the Kleiss--Kuijf basis expresses the integrand as a sum of products of two Parke--Taylor factors. After integration, this gives a sum of BS amplitudes with coefficients $n^{YM}$. The graph structure of these coefficients follows from the recursive expansion of Einstein--Yang--Mills (EYM) amplitudes in pure YM amplitudes. The master-chain and planted nodes play the roles of gluons and gravitons, respectively. Fixing the reference order $\rho$ obscures invariance under permutations of the planted nodes in $H$. The BCJ relations restore this invariance.
The unifying relations give two NLSM graphic rules, one for each form of the longitudinal operator $L$. The pairing form gives a simpler rule for the YM graphs, and the product form is used for the off-shell expansion in Section~4. We derive both rules in the next section.

\subsection{Berends--Giele currents in YM and NLSM}
\label{sec:BG currents}
The unifying relations extend off shell by applying transmutation operators to YM multiparticle currents \cite{GuoYan}. Comparing the transmuted YM recursion with the NLSM recursion identifies the corresponding NLSM currents and any additional terms that arise off shell.

In Feynman gauge, we use the pure YM Lagrangian with gauge coupling,
\begin{equation}
 \mathcal{L}_{\mathrm{YM}}
 =-\operatorname{Tr}\!\left[
 \frac14 F_{\mu\nu}F^{\mu\nu}+\frac12(\partial_\mu A^\mu)^2
 \right],
 \qquad
  F_{\mu\nu}=\partial_\mu A_\nu-\partial_\nu A_\mu-\tfrac12[A_\mu,A_\nu].
\end{equation}
For an ordered word $P$ of $r$ input legs, let $p_P=\sum_{a\in P}p_a$ be its total momentum and $T^P=T^{a_1}\cdots T^{a_r}$ the ordered product of color generators, where $a_i$ denotes the color label of the $i$th leg in $P$. The perturbiner expansion of the gauge field is
\begin{equation}
 A^\mu(x)=\sum_{P\ne\varnothing} A^\mu (P)\,T^P e^{p_P\cdot x},
\end{equation}
where each coefficient $A^\mu(P)$ is a color-ordered BG current. Substitution into the field equation gives, 
\begin{equation}
\begin{split}
 p_P^2 A_P^\mu
 &= \frac12\sum_{P=QR}\left[
 \big((p_P+p_R)\cdot A(Q)\big)A^\mu(R)
 +\frac12(p_Q-p_R)^\mu(A(Q)\cdot A(R))
 -(Q\leftrightarrow R)\right]\\
 &\quad+\frac14\sum_{P=QRU}\Big[
  2(A(Q)\cdot A(U))A(R)^\mu-(A(Q)\cdot A(R))A^\mu(U)\\
 &\qquad\qquad\qquad -(A(R)\cdot A(U))A(Q)^\mu\Big].
\end{split}
\label{eq:YM BG recursion}
\end{equation}
The sums run over splits of $P$ into two or three nonempty consecutive subwords. The single-particle inputs are $A_a^\mu=\epsilon_a^\mu$, and their momenta and polarization remain unconstrained in the recursion. The color-ordered YM amplitude is written in terms of the contraction as
\begin{equation}
	\mathcal{A}^{\text{YM}}(1,\dots,n)= \lim_{s_{1\dots n-1} \to 0} s_{1\dots n-1} A(1,\dots n-1) \cdot A(n) ,
\end{equation}
The YM BG recursion also provides the starting point for the off-shell expansion.

For the NLSM, we use the cubic $XYZ$ representation \cite{CheungShen,MizeraSkrzypek} with both cubic interaction coefficients set to $\tfrac12$ to match the YM normalization,
\begin{equation} 
\begin{split}
 \mathcal{L}_{\mathrm{NLSM}}
 &=\operatorname{Tr}\!\big[
 X_\mu\Box Z^\mu+\tfrac12 Y\Box Y
  +\tfrac12(\partial_\mu X_\nu-\partial_\nu X_\mu)[Z^\mu,Z^\nu]
  +\tfrac12 Z^\mu[Y,\partial_\mu Y]\big].
\end{split}
\end{equation}
The three fields have perturbiner expansions in the same ordered words,
\begin{equation}
\begin{aligned}
 X^\mu(x)&=\sum_{P\ne\varnothing} X^\mu(P)\,T^P e^{p_P\cdot x},\\
 Y(x)&=\sum_{P\ne\varnothing} Y(P)\,T^P e^{p_P\cdot x},\\
 Z^\mu(x)&=\sum_{P\ne\varnothing} Z^\mu(P)\,T^P e^{p_P\cdot x}.
\end{aligned}
\end{equation}
We take the longitudinal $Z$ inputs in $P$ on shell. Substituting the perturbiner expansions into the field equations and using $p_Q\cdot Z(Q)=0$ then gives
\begin{align}
 p_P^2 X_P^\mu
 &=-\sum_{P=QR}\left[
 p_R^\mu\left(\tfrac12 Y(Q) Y(R)+Z(Q)\cdot X(R)\right)
 +(p_Q\cdot Z(R))X^\mu(Q)-(Q\leftrightarrow R)\right],\\
 p_P^2 Y_P
 &=-\sum_{P=QR}\left[Y(Q)(p_Q\cdot Z(R))-(Q\leftrightarrow R)\right],\\
 p_P^2 Z_P^\mu
 &=-\sum_{P=QR}\left[Z^\mu (Q)(p_Q\cdot Z(R))-(Q\leftrightarrow R)\right].
\end{align}
For $P=(1,\dots,n-1)$, the color-ordered NLSM amplitude is obtained by amputating the root propagator and taking the on-shell limit,
\begin{equation}
	\mathcal{A}^{\text{NLSM}}(1,\dots,n) = \lim_{p_P^2\to 0}
	p_P^2\big[X(P)\cdot Z(n)+Z(P)\cdot X(n)+Y(P)Y(n)\big].
\end{equation}
The coefficients $A(P)^\mu$, $X(P)^\mu$, $Z(P)^\mu$ and $Y(P)$ are the BG currents of their respective theories. We refer to them as multiparticle currents when off-shell momenta are allowed for the input legs.

We contract $A(P)$ with $A^\mu(n)=\epsilon_n^\mu$ for an additional leg $n\notin P$ with off-shell momentum $p_n$. For the NLSM, we take two $Y$ legs and $n-2$ longitudinal $Z$ legs. With legs $1$ and $n$ chosen as the $Y$ legs, the transmutation gives
\begin{equation}
 L \cdot \mathcal{T}[1 n]\cdot
 \big(A(P)\cdot A(n)\big)=Y(P)Y(n), 
\end{equation}
The trace selects the two $Y$ legs. With the $Z$ inputs in $P$ on shell, this current-level unifying relation holds algebraically at arbitrary total momentum, with the remaining legs allowed to stay off shell.

\subsection{The off-shell expansion in YM theory}
\label{sec:YM off-shell expansion}
The colour-ordered $n$-point YM amplitude has the DDM expansion
\begin{equation}
	\mathcal{A}^{\text{YM}}(1,\dots,n) = \sum_{\beta\in S(2,\dots,n-1)} n^{\text{YM}}(1,\beta,n) \mathcal{A}^{\text{BS}}(1,\dots,n|1,\beta,n),
\end{equation} where $\mathcal{A}^{BS}$ is the $n$-point bi-adjoint scalar amplitude. In terms of the BS BG current,
\begin{equation}
	\mathcal{A}^{\text{BS}}(1,\dots,n|1,\beta,n) = \left[s_{1\dots n-1} \phi(1,\dots,n-1|1,\beta) \right]|_{s_{1\dots n-1}=p_n^2=0},
	\label{eq:BS amplitude}
\end{equation} where $s_{1\dots n-1}\equiv(p_1+\dots+p_{n-1})^2$ and $\phi(1,\dots,n-1|1,\beta)$ is the BS current. The on-shell amplitude is obtained by multiplying the current by $s_{1\dots n-1}$ and then taking $p_n^2=0$. The YM numerator contains $\epsilon_n$ at the end of its master chain. We define the effective current by
\begin{equation}
	J^{\rho}(1,\dots,n-1) = \sum_{\beta \in P(2,\dots,n-1)} n^{\rho}(1,\beta) \phi(1,\dots,n-1|1,\beta) ,
	\label{eq:effective current}
\end{equation} so the amplitude is
\begin{equation}
	\mathcal{A}^{\text{YM}}(1,\dots,n)= [s_{1\dots n-1} (\epsilon_n)_{\rho} J^{\rho}(1,\dots,n-1)]|_{s_{1\dots n-1}=p_n^2 =0}.
	\label{eq:amplitude via J}
\end{equation}

We compute the open-index numerator $n^{\rho}$ graph by graph. Removing $(\epsilon_n)_{\rho}$ from the master-chain factor in \eqref{eq:W} leaves a vector with an open Lorentz index $\rho$,
\begin{equation}
	W^{\rho}=\big(\epsilon_1\cdot F_{\alpha(1)}\cdot F_{\alpha(2)}\cdots F_{\alpha(s)}\big)^{\rho},
	\label{eq:open master chain}
\end{equation}
The open index $\rho$ replaces leg~$n$ at the end of the master chain. We evaluate the planted nodes in the reference order of Section~2.2 and retain the phase $(-1)^m$. For a lower-point current with input word $P=(a_1,\dots,a_r)$, the corresponding reference order is $(a_2,\dots,a_r)$. Contracting with $(\epsilon_n)_{\rho}$ recovers the on-shell numerator computed in the same order,
\begin{equation}
	(\epsilon_n)_{\rho}\,n^{\rho}(1,\beta)=n^{\text{YM}}(1,\beta,n).
	\label{eq:onshell numerator}
\end{equation}
The open index marks the insertion of the off-shell leg. The scalar factors in the expansion are supplied by the BS current $\phi$.

The effective current in \eqref{eq:effective current} has the same graphic expansion as the amplitude. The graph weights of Section~2.2 use the normalization of the Feynman-gauge current in \eqref{eq:YM BG recursion}. For on-shell transverse inputs, $p_i^2=p_i\cdot\epsilon_i=0$ for $1\le i<n$, and an off-shell leg $n$ with $s_{1\dots n-1}\ne0$, the decomposition of Wu and Du \cite{WuDu} in this normalization reads
\begin{equation}
	A^{\rho}(1,\dots,n-1)=J^{\rho}(1,\dots,n-1)+K^{\rho}(1,\dots,n-1)+L^{\rho}(1,\dots,n-1),
	\label{eq:BG decomposition}
\end{equation}
where the longitudinal term $K^{\rho}$ is proportional to the total momentum of the on-shell legs and is given by
\begin{equation}
	K^{\rho}(1,\dots,n-1)=\frac{1}{2s_{1\dots n-1}}\,p^{\rho}_{1,n-1}\sum_{i=1}^{n-2}J(1,\dots,i)\cdot J(i+1,\dots,n-1) ,
	\label{eq:K current}
\end{equation}
with $p_{1,n-1}=p_1+\dots+p_{n-1}$. The iterated term $L^{\rho}$ is a sum of currents in which blocks of consecutive legs are replaced by the corresponding $K$ currents,
\begin{equation}
	L^{\rho}(1,\dots,n-1)=\sum_{\{a_i,b_i\}}(-1)^{I+1}\,A^{\rho}\big(\dots,K(a_1,b_1),\dots,K(a_I,b_I),\dots\big),
	\label{eq:L current}
\end{equation}
where $1\le a_1<b_1<a_2<b_2<\dots<a_I<b_I\le n-1$, with $(a_1,b_1)=(1,n-1)$ excluded when $I=1$. The excluded one-block term would give the single-leg current $\mathcal{J}^{\rho}(K(1,n-1))=K^{\rho}(1,\dots,n-1)$, already present in \eqref{eq:BG decomposition}. Each retained block $(a_i,\dots,b_i)$ is treated as a single leg with polarization $K(a_i,b_i)\equiv K(a_i,\dots,b_i)$ and momentum $p_{a_i}+\dots+p_{b_i}$. The squared invariant mass of a block is
\begin{equation}
	s_{a\dots b}\equiv\big(p_a+p_{a+1}+\dots+p_b\big)^2
	\label{eq:sab}
\end{equation}
The denominator $s_{1\dots n-1}$ in \eqref{eq:K current} corresponds to $a=1$, $b=n-1$. For a two-leg block, $s_{a\dots b}$ reduces to $s_{ij}=(p_i+p_j)^2=2p_i\cdot p_j$. The decomposition in \eqref{eq:BG decomposition} also applies to lower-point currents if we set $L^{\rho}=0$ for a two-point current and $K^{\rho}=L^{\rho}=0$ for a one-point current, so that $\mathcal{J}^{\rho}(l)=J^{\rho}(l)=\epsilon_l^{\rho}$.

Both additional contributions drop out of the on-shell amplitude. The term $K^{\rho}$ is proportional to $p_{1,n-1}^{\rho}$, so its contraction with the on-shell polarization vanishes by $\epsilon_n\cdot p_{1,n-1}=-\epsilon_n\cdot p_n=0$. The contraction $\epsilon_n\cdot L$ vanishes in this limit by the Wu--Du BG identity for currents with a block polarization proportional to its momentum. The effective current therefore suffices for the amplitude in \eqref{eq:amplitude via J}, giving the DDM expansion in \eqref{eq:DDM}. For the bi-adjoint scalar theory, $\phi$ is already the full BG current.

\section{NLSM graphic rules from differential operators}
The transmutation in \eqref{eq:nlsm transmutation} maps the YM amplitude to the NLSM amplitude through $L\cdot\mathcal{T}_{1n}$, with $L=\prod_{i=2}^{n-1}L_i$ and $L_i$ given by \eqref{eq:Li}. The pairing and product forms of $L$ give different graphic rules and agree on the on-shell amplitude. We derive the pairing rule in \S\ref{sec:pairing form} and the product rule in \S\ref{sec:product form}. Their numerators are denoted by $n^{\text{NLSM}}_{\text{pair}}(1,\beta,n)$ and $n^{\text{NLSM}}(1,\beta,n)$, respectively. Section~4 uses the product rule for the off-shell expansion.

\subsection{NLSM graphic rules from \texorpdfstring{$\sum_{\rho}\prod_{(i,j)\in\rho} L_{ij}$}{the pairing form of L}}
\label{sec:pairing form}
The BS amplitudes in \eqref{eq:DDM} are independent of the polarisation vectors, so the transmutation acts only on the coefficients. The NLSM amplitude therefore has the expansion
\begin{equation}
	\mathcal{A}_{\text{NLSM}}(1,\dots,n)=\sum_{\beta \in P(2,\dots,n-1)} n^{\text{NLSM}}(1,\beta,n)\, \mathcal{A}^{\text{BS}}(1,\dots,n\,|\,1,\beta,n),
	\label{eq:nlsm amplitude}
\end{equation}
with
\begin{equation}
	n^{\text{NLSM}}(1,\beta,n)=L\, \cdot \mathcal{T}_{1n}\cdot \,n^{\text{YM}}(1,\beta,n) .
	\label{eq:nlsm numerator}
\end{equation}

An independent construction of the NLSM expansion in BS amplitudes uses Adler's zero together with the double-copy structure \cite{ZhouWeiNLSM}.

The Ward identity relates products of the operators $L_i$ to the pair operators $L_{ij}$.  
Since $L_{ij}$ commutes with the Ward operators of the remaining legs, the same argument applies successively to those legs. The resulting operator relation on physical amplitudes is the pairing form \cite{CheungShenWen},
\begin{equation}
 L=\prod_{i\in S}L_i=\sum_{\rho}\prod_{(i,j)\in\rho}L_{ij}+\cdots ,
 \label{eq:L matching}
\end{equation}
where $\rho$ runs over the perfect pairings of $S$. The ellipsis records the rightmost Ward terms and the residual $\Delta_i$ terms discarded in the argument above. The tree weights and sums are given in steps~3--4 below for the pairing form and in steps~3--4 of \S\ref{sec:product form} for the product form.

\paragraph{Step 1. Constructing the trees}
The $(n-1)!$ increasing trees are those of step~1 of the YM rule. Each tree is rooted at particle $1$ and has particle $n$ as a leaf.

\paragraph{Step 2. Selecting admissible trees}
We realize $\mathcal{T}_{1n}$ by choosing $\epsilon_1$ and $\epsilon_n$ in extra dimensions. Their contractions with the momenta and the other polarization vectors vanish, with $\epsilon_1\epsilon_n\to1$. The master-chain factor in \eqref{eq:W} survives only when particle $n$ attaches directly to the root $1$. The master chain is then just the edge $1$--$n$ and contributes a factor of $1$. This admissibility condition applies to both forms of $L$. The planted paths of an admissible tree contain the remaining $n-2$ edges.

\paragraph{Step 3. Pairing-form path weights}
The operator $L_{ij}$ differentiates with respect to $e_ie_j$. Thus each surviving pair must correspond to a polarization contraction between consecutive nodes of a planted path. A path $v_0\to v_1\to\cdots\to v_\ell$ carries polarization vectors at its first $\ell$ nodes, $v_0,v_1,\dots,v_{\ell-1}$, and momentum $p_{v_\ell}$ at its endpoint. A perfect pairing exists only for even $\ell$. In that case the unique pairing is the one between consecutive nodes,
\begin{equation}
\rho_{\text{adj}}=\bigl\{(v_0,v_1),(v_2,v_3),\dots\bigr\}.
\label{eq:adjacent pairing}
\end{equation}
Consequently a planted path with $\ell$ edges is replaced by
\begin{equation}
\epsilon_{v_0}\cdot F_{v_1}\cdots F_{v_{\ell-1}}\cdot p_{v_\ell}
\ \longrightarrow\
w_{\text{pair}}=
\begin{cases}
(p_{v_0}p_{v_1})(p_{v_1}p_{v_2})\cdots(p_{v_{\ell-1}}p_{v_\ell}), & \ell\ \text{even},\\[2pt]
0, & \ell\ \text{odd},
\end{cases}
\label{eq:pair weight}
\end{equation}
The sign $(-1)^{\ell/2}$ from expanding the field strengths cancels the $\ell/2$ minus signs carried by the pair operators. The edges of an even path determine its weight. The reference order of the planted nodes, denoted here by $\rho_{\mathrm{ref}}$, determines how a tree splits into paths and can therefore affect which trees survive the even-length condition. We use the same $\rho_{\mathrm{ref}}$ for all numerators in a given expansion.

\paragraph{Step 4. Summing the pairing-form weights}
Every surviving tree has $m=n-2$ planted nodes, so the YM phase is $(-1)^m=(-1)^{n-2}$. The numerator is
\begin{equation}
n^{\text{NLSM}}_{\text{pair}}(1,\beta,n)
=(-1)^{n-2}\!\!\sum_{\substack{\text{admissible trees}\\[1pt]\text{all paths of even length}}}\;
\prod_{\substack{\text{edges }(u,v)\\ (u,v)\ne(1,n)}}(p_up_v) ,
\label{eq:pair rule}
\end{equation}
The sum runs over admissible trees whose planted paths all have even length. The phase is common to all surviving trees and gives the overall sign of the numerator.

\paragraph{Examples of the pairing form}
In this four-point example we use $\rho_{\mathrm{ref}}=(3,2)$ for both orderings of $\beta$, following Du and Teng \cite{DuTeng}. For $\beta=\{2,3\}$, two of the six trees are admissible. The tree with edges $1$--$2$, $1$--$3$ and $1$--$4$ has two paths of length one and contributes zero. The tree with edges $1$--$2$, $2$--$3$ and $1$--$4$ has the single planted path $3\to2\to1$ and survives, giving
\begin{equation}
n^{\text{NLSM}}_{\text{pair}}(1,\{2,3\},4)=(p_1p_2)(p_2p_3)=\frac{s_{12}s_{23}}{4},
\qquad
n^{\text{NLSM}}_{\text{pair}}(1,\{3,2\},4)=0 ,
\label{eq:pair 4pt}
\end{equation}
For $\beta=\{3,2\}$, the increasing order is $1\prec3\prec2\prec4$, while the reference order remains $(3,2)$. The non-star admissible tree is then traversed along $3\to1$ and $2\to3$, giving two paths of length one. The star tree also gives zero. This reproduces their four-point numerators in the present convention. Since $\sum_b\ell_b=n-2$, an admissible tree at odd $n$ must have at least one odd-length path, and all pairing-form numerators vanish.

\subsection{NLSM graphic rules from \texorpdfstring{$\prod_i L_i$}{the product form of L}}
\label{sec:product form}
Steps~1 and~2 give the same admissible trees for both forms of $L$. The terms involving $\mathcal{W}_i$ and $\Delta_i$ require care off shell. For the off-shell expansion in Section~4 we therefore use the graphic rule obtained from the product form $L=\prod_i L_i$.
\paragraph{Step 3. Product-form path weights}
The product $L=\prod_i L_i$ removes the remaining polarization vectors one at a time. Each $\epsilon_i$ occurs exactly once in a graph. The derivative in $L_i$ replaces $\epsilon_ip_j$ by $p_ip_j$ and annihilates terms in which $\epsilon_i$ is contracted with another polarization vector. Thus a planted path of any length contributes
\begin{equation}
\epsilon_{v_0}\cdot F_{v_1}\cdot F_{v_2}\cdots F_{v_{\ell-1}}\cdot p_{v_\ell}
\ \longrightarrow\
w=(p_{v_0}p_{v_1})(p_{v_1}p_{v_2})\cdots(p_{v_{\ell-1}}p_{v_\ell}) ,
\label{eq:nlsm weight}
\end{equation}
Every edge $(u,v)$ on a planted path contributes one factor $p_up_v$. Each edge outside the master chain belongs to exactly one such path, so the total weight is the product of $p_up_v$ over all edges except $1$--$n$. The weight is therefore independent of the reference order $\rho_{\mathrm{ref}}$.

\paragraph{Step 4. Summing the product-form weights}
Summing the weights of all admissible trees and including the common phase $(-1)^{n-2}$ gives
\begin{equation}
	n^{\text{NLSM}}(1,\beta,n)=(-1)^{n-2}\sum_{\text{admissible trees}}\ \prod_{\substack{\text{edges }(u,v)\\ (u,v)\ne(1,n)}} (p_up_v) .
	\label{eq:nlsm rule}
\end{equation}
Each numerator is a polynomial in the contractions $p_ip_j$ and receives contributions from $(n-2)!$ admissible trees.

\paragraph{Examples of the product form}
For $n=4$ and $\beta=\{2,3\}$, the two admissible trees have weights $(p_1p_2)(p_1p_3)$ and $(p_1p_2)(p_2p_3)$. The numerators for both orders are
\begin{align}
	n^{\text{NLSM}}(1,\{2,3\},4)&=(p_1p_2)\big[(p_1p_3)+(p_2p_3)\big],\label{eq:nlsm 4pt alpha}\\
	n^{\text{NLSM}}(1,\{3,2\},4)&=(p_1p_3)\big[(p_1p_2)+(p_2p_3)\big],\label{eq:nlsm 4pt beta}
\end{align}
where the second line uses the reversed order $1\prec3\prec2\prec4$. At five points, each numerator is again a sum over $3!=6$ admissible trees. The sum factorizes because the parent of each planted node can be chosen independently from the labels that precede it in \eqref{eq:increasing order}, giving
\begin{equation}
	n^{\text{NLSM}}(1,\beta,n)=(-1)^{n-2}\prod_{j=1}^{n-2}\Big(\sum_{i=0}^{j-1}p_{\beta(i)}p_{\beta(j)}\Big),\qquad \beta(0)\equiv1 ,
	\label{eq:nlsm factorized}
\end{equation}
The $j$th factor contracts $p_{\beta(j)}$ with the total momentum of the labels preceding it. For $n=5$ and $\beta=\{\beta(1),\beta(2),\beta(3)\}$, the six numerators are
\begin{align*}
	n^{\text{NLSM}}(1,\{2,3,4\},5)&=-(p_1p_2)\big(p_1p_3+p_2p_3\big)\big(p_1p_4+p_2p_4+p_3p_4\big),\\
	n^{\text{NLSM}}(1,\{2,4,3\},5)&=-(p_1p_2)\big(p_1p_4+p_2p_4\big)\big(p_1p_3+p_2p_3+p_3p_4\big),\\
	n^{\text{NLSM}}(1,\{3,2,4\},5)&=-(p_1p_3)\big(p_1p_2+p_2p_3\big)\big(p_1p_4+p_2p_4+p_3p_4\big),\\
	n^{\text{NLSM}}(1,\{3,4,2\},5)&=-(p_1p_3)\big(p_1p_4+p_3p_4\big)\big(p_1p_2+p_2p_3+p_2p_4\big),\\
	n^{\text{NLSM}}(1,\{4,2,3\},5)&=-(p_1p_4)\big(p_1p_2+p_2p_4\big)\big(p_1p_3+p_2p_3+p_3p_4\big),\\
	n^{\text{NLSM}}(1,\{4,3,2\},5)&=-(p_1p_4)\big(p_1p_3+p_3p_4\big)\big(p_1p_2+p_2p_3+p_2p_4\big),
\end{align*}
The expressions include the phase $(-1)^3=-1$. Each product of three linear factors collects the six monomials from \eqref{eq:nlsm rule}. More generally, the numerator factorizes as
\begin{equation}
	n^{\text{NLSM}}(1,\beta,n)=(-1)^{n-2}\prod_{j=1}^{n-2}p_{\beta(j)}(p_1+\sum_{i=1}^{j-1}p_{\beta(i)}).
	\label{eq:nlsm momentum conservative}
\end{equation}
The product in \eqref{eq:nlsm momentum conservative} is the diagonal field-theory KLT momentum kernel \cite{KLTKernel} in the dot-product convention of abelian Z-theory \cite{CarrascoMafraSchlotterer}. On the diagonal, appending $\beta(j)$ to both words multiplies the kernel by $p_{\beta(j)}\cdot(p_1+\sum_{i<j}p_{\beta(i)})$, with the empty-word kernel equal to $1$. Thus our numerator is $(-1)^{n-2}S[\beta|\beta]_1$ in this convention. The on-shell Z-theory formula uses the same diagonal kernel with its overall sign $(-1)^{n/2}$ at even $n$. The graphic construction here identifies the product representative that enters the off-shell current expansion.

Using momentum conservation and the on-shell condition $p_{\beta(j)}^2=0$, we obtain
\begin{equation}
	n^{\text{NLSM}}(1,\beta,n)=\prod_{j=1}^{n-2}p_{\beta(j)}(p_n+\sum_{i=j}^{n-2}p_{\beta(i)}) = (-1)^{n-2} n^{\text{NLSM}}(n,\beta^{R},1),
\end{equation} where $\beta^R$ denotes the reverse of the ordering $\beta$.

\paragraph{Comparison of the two forms}
The two rules differ in step~3. They assign the same weight to even-length paths and therefore agree on any tree whose paths are all even. For odd-length paths, the pairing form gives zero and the product form in \eqref{eq:nlsm weight} gives $\prod_t p_{v_t}p_{v_{t+1}}$. At four points, for example,
\begin{equation}
n^{\text{NLSM}}(1,\{2,3\},4)-n^{\text{NLSM}}_{\text{pair}}(1,\{2,3\},4)=(p_1p_2)(p_1p_3),
\end{equation}
which is the contribution of the tree with two paths of length one. The difference between the operator forms consists of terms involving $\mathcal{W}_i$. These terms drop out of physical amplitudes and can contribute to individual graphs.

Both sets of numerators follow from transmuting the YM numerators as in \eqref{eq:nlsm numerator} and inherit the BCJ relations \cite{Bern:2008qj}. For the off-shell expansion in Section~4, we use the product-form numerators in \eqref{eq:nlsm rule}. The Ward-identity terms discarded in the pairing form can contribute to off-shell currents.

\section{Off-shell expansions of BG currents in NLSM}
We apply the unifying relations to the YM BG current decomposition reviewed in \S\ref{sec:YM off-shell expansion} to obtain the NLSM expansion with one off-shell leg. Related graph-based BCJ relations for BS and YM currents have been derived using BG recursion \cite{DuWuGraphBCJ}.

We take legs $1$ and $n$ in the $Y$ state, with one-particle values $Y(1)=Y(n)=1$, and assign longitudinal $Z$ states $Z_i^{\mu}=p_i^{\mu}$ to legs $2\le i\le n-1$. Only the root leg $n$ is off shell. The $Y$-current relation from \S\ref{sec:BG currents} gives
\begin{equation}
 \left(\prod_{i=2}^{n-1}L_i\right)\mathcal{T}_{1n}
 \big[(\epsilon_n)_{\rho}A^{\rho}(1,\dots,n-1)\big]
 =Y(1,\dots , n-1)Y(n),
 \label{eq:Y current transmutation}
\end{equation}
where both currents use the normalization of \eqref{eq:BG decomposition}. The trace operator $\mathcal{T}_{1n}=\partial_{\epsilon_1\epsilon_n}$ selects the contraction of the two polarizations associated with the $Y$ states. We write the BG current $Y(1,\dots,n-1)$ in the form
\begin{equation}
	Y(1,\dots,n-1) = \sum_{\beta} n^{\text{NLSM}}(1,\beta,n) \phi(1,\dots,n-1|1,\beta) + Y^{e}(1,\dots,n-1),
\end{equation}
Here $Y^{e}(1,\dots,n-1)$ denotes the possible off-shell correction to the BS-current expansion. To determine it, we insert the decomposition \eqref{eq:BG decomposition} into the left-hand side of \eqref{eq:Y current transmutation}. Transmuting the effective term $J^\rho$ gives the BS-current sum with numerators $n^{\text{NLSM}}(1,\beta,n)$ computed by the product-form graphic rule.

To analyze the remaining terms $K^\rho$ and $L^\rho$, we use a dimensional-reduction realization of the trace operator \cite{CheungRemmenShenWen}. We choose the polarizations of legs $1$ and $n$ in the extra dimensions, with
\begin{equation}
 \epsilon_n\cdot p_i=0\quad(1\le i\le n),\qquad
 \epsilon_n\cdot\epsilon_i=0\quad(2\le i\le n-1),\qquad
 \epsilon_n\cdot\epsilon_1=1 .
 \label{eq:dimensional reduction}
\end{equation}
The contraction with $\epsilon_n$ selects terms whose open Lorentz index is carried by $\epsilon_1$. Since $K^\rho$ is proportional to the total momentum, it obeys
\begin{equation}
	(\epsilon_{n})_{\rho} K^{\rho}(1,\dots,n-1)=0.
\end{equation}
The iterated term $L^\rho$ contains currents in which consecutive blocks of legs are replaced by the corresponding $K^\rho(a_i,b_i)$. If leg~$1$ lies in a replaced block, $\epsilon_1$ enters only through the scalar multiplying the block momentum. The trace projection therefore selects terms in which leg~$1$ lies outside all the replaced blocks. With the choice \eqref{eq:dimensional reduction}, we have
\begin{equation}
	(\epsilon_n)_\rho L^{\rho}(1,\dots,n-1)=
	\sum_{\substack{\{a_i,b_i\}\\a_1>1}}(-1)^{I+1}(\epsilon_n)_\rho
	A^{\rho}(1,\dots,K(a_1,b_1),\dots,K(a_I,b_I),\dots).
\end{equation}
For each block $B=(a_i,\dots,b_i)$, write its polarization as
\begin{equation}
	K^\rho(B)=p_B^\rho\,c_B,\qquad
	c_B=\frac{1}{2s_B}\sum_{B=XY}J(X)\cdot J(Y),
\end{equation}
where $B=XY$ denotes an ordered split into two nonempty subwords. The BG recursion \eqref{eq:YM BG recursion} is multilinear in its input polarizations, including those of the blocks. For $B_i=(a_i,\dots,b_i)$, this gives
\begin{equation}
	A^\rho(1,\dots,K(B_1),\dots,K(B_I),\dots)
	=\left(\prod_{i=1}^{I}c_{B_i}\right)
	A^\rho(1,\dots,p_{B_1},\dots,p_{B_I},\dots),
\end{equation}
where the momentum and polarization assigned to each block on the right are both $p_{B_i}$.

Let $x$ and $y$ be the numbers of legs in $X$ and $Y$. Each monomial of $J(X)$ contains $x$ polarizations, $x-1$ scalar products and one open index, with analogous counts for $J(Y)$. Contracting the open indices places $x+y$ polarizations in $x+y-1$ scalar products. At least one factor is therefore a contraction $\epsilon_i\cdot\epsilon_j$ of two polarizations in each term of $c_B$. The longitudinal operator product hence annihilates $c_B$ since each $L_i$ differentiates only momentum--polarization contractions. This applies to every projected block contribution, giving
\begin{equation}
	L \cdot \mathcal{T}_{1n} 
	\big[(\epsilon_n)_{\rho}A^{\rho}(1,\dots,n-1)\big] = L \cdot \mathcal{T}_{1n} \big[(\epsilon_n)_{\rho}J^{\rho}(1,\dots,n-1)\big],
\end{equation}
The right-hand side gives the BS-current sum in the expansion of $Y$. Hence $Y^{e}=0$, and the exact off-shell NLSM expansion is
\begin{equation}
	Y(1,\dots,n-1) = \sum_{\beta\in P(2,\dots,n-1)} n^{\text{NLSM}}(1,\beta,n)\,\phi(1,\dots,n-1|1,\beta).
	\label{eq:effective to NLSM}
\end{equation} 
The derivation extends the product-form graphic rule to an NLSM current with one off-shell leg. The transmuted effective YM current therefore supplies the full BS-current expansion, with the same numerators as in the on-shell amplitude. Multiplying both sides by $s_{1\dots n-1}$ and taking the on-shell limit with $p_n=-p_{1\dots n-1}$ recovers the amplitude expansion \eqref{eq:nlsm amplitude} by \eqref{eq:BS amplitude}.

\section{Conclusions}
We derived two graphic rules for the NLSM by applying the trace operator together with the pairing or product form of the longitudinal operator to YM BCJ numerators. Using the BCJ relations, one can show that the two sets of numerators are equivalent in the on-shell amplitude expansion. Both rules therefore reproduce the same NLSM amplitude.

For the off-shell expansion, we choose the graphic rule derived from the product form of the longitudinal operator and trace operator, which is easy to generalize to off-shell. Combining this rule with the off-shell unifying relation and the YM BG current decomposition, we obtain an exact expansion of the NLSM Y-current.

Extending the expansion to two or more off-shell legs requires determining whether additional terms arise and how to express them in terms of multiparticle currents. A expansion relation of amplitudes with two off-shell legs would provide the tree-level input for constructing one-loop expansion relations by sewing procedure. We leave this for the future.

\section*{Acknowledgments}
This work originated from discussions with Yi-Xiao Tao; I sincerely thank him for his advice. I am also grateful to Xin Yan for reviewing part of section 2.

\bibliographystyle{JHEP}
\bibliography{refs}

\end{document}